\documentclass[11pt,a4paper]{article}
\usepackage[T1]{fontenc}
\usepackage{lmodern}
\usepackage[margin=27mm]{geometry}
\usepackage{amsmath,amssymb,graphicx,booktabs}
\usepackage[authoryear,round,semicolon]{natbib}
\setcitestyle{aysep={}}
\usepackage{caption}
\usepackage[hidelinks]{hyperref}
\usepackage{microtype}
\hypersetup{
  pdftitle={How access assignments shape audits of protected vector search},
  pdfauthor={Sergei Kurilenko},
  pdfsubject={Policy-conditioned vector retrieval},
  pdfkeywords={vector retrieval, access control, snapshot audit, ranking stability}
}
\newcommand{\AbsentPositive}{150}
\newcommand{\AltPerfect}{25/25}
\newcommand{\AltPositiveIntervals}{25/25}
\newcommand{\AvailablePositive}{78,462}

\newcommand{\BeirZeros}{25,000}
\newcommand{\BlockTriples}{25}
\newcommand{\BlockZeroIntervals}{50/50}
\newcommand{\BlockedPositive}{496,248}
\newcommand{\CohortTotal}{19,486}

\newcommand{\ExampleAvailable}{1,726}
\newcommand{\ExampleQueries}{15,809}
\newcommand{\ExampleSeed}{20261201}
\newcommand{\GeometrySubsets}{4,096 and 2,048}

\newcommand{\HierarchyPass}{45/45}

\newcommand{\MedquadWeight}{82.50\%}
\newcommand{\MissingRefsBeir}{5}
\newcommand{\MissingRefsFiqa}{38}
\newcommand{\OpenAucPermuted}{0.49656--0.50402}
\newcommand{\OpenAucReference}{0.59969--0.82678}
\newcommand{\OpenPosChanges}{0}
\newcommand{\OpenStrictLosses}{23}

\newcommand{\OpenTieLosses}{10}

\newcommand{\OverlapEvaluations}{97,430}
\newcommand{\OverlapTarget}{99\%}
\newcommand{\PassedCases}{75}
\newcommand{\ProtectedAucCoverage}{95\%}
\newcommand{\ProtectedAucEnvelope}{0.44820--0.54819}
\newcommand{\ProtectedAucInclusion}{750/750}
\newcommand{\ProtectedAucPoints}{0.48410--0.51229}

\newcommand{\ProtectedCertRange}{98.61340\%--100.00000\%}

\newcommand{\ProtectedReplaced}{322}
\newcommand{\ProtectedReplacedRate}{0.05601\%}
\newcommand{\ProtectedStrictRate}{0.01463\%}
\newcommand{\ProtectedTiedRate}{43.51\%}
\newcommand{\QuarterAlpha}{0.0002}
\newcommand{\QuarterFamily}{250}
\newcommand{\QuarterRadius}{0.04291932}
\newcommand{\ReplMultiLoss}{0}
\newcommand{\RetrievalSlopeSigns}{20/20}
\newcommand{\SearchCases}{75}
\newcommand{\SearchEvaluations}{574,860}
\newcommand{\SearchSlots}{5,748,600}
\newcommand{\SecondaryOnly}{4,359}
\newcommand{\SnapshotReleases}{750}
\newcommand{\StabilityMaxU}{1}
\newcommand{\StorageGrowth}{24.22\%--25.11\%}
\newcommand{\StoredQueries}{29,209}
\newcommand{\StrictDecrease}{1}
\newcommand{\StrictDiffSum}{$-0.013514$}

\newcommand{\StrictLosses}{84}
\newcommand{\StrictNoPos}{81}

\newcommand{\StrictUntouched}{2}
\newcommand{\StrictWithPos}{3}
\newcommand{\TauCount}{36}
\newcommand{\TieDecrease}{5}
\newcommand{\TieDiffSum}{$0.000000$}
\newcommand{\TieFrequency}{0.095\%}
\newcommand{\TieIncrease}{5}
\newcommand{\TieLosses}{238}

\newcommand{\TieShare}{73.9\%}

\newcommand{\TieWithPos}{98}
\newcommand{\CThreeRowsCorpora}{%
BEIR-4 & 43,147 & 6,752 & 3,029 & test \\
FiQA & 57,600 & 6,648 & 648 & test \\
MedQuAD & 15,809 & 15,809 & 15,809 & paired-uid \\
}
\newcommand{\CThreeRowsGrid}{%
0 & 30 & 0.49656--0.50402 & 0.49597--0.50243 & -0.00487--0.00755 \\
0.25 & 30 & 0.50019--0.54001 & 0.49658--0.50344 & 0.00033--0.04023 \\
0.5 & 30 & 0.51804--0.60053 & 0.49580--0.50513 & 0.02181--0.10062 \\
0.75 & 30 & 0.54959--0.69654 & 0.49706--0.50291 & 0.05172--0.19942 \\
1 & 30 & 0.59969--0.82678 & 0.49744--0.50257 & 0.09857--0.32555 \\
}
\newcommand{\CThreeRowsConfirmatory}{%
x02 & 14,000 & 0.010000 & 0.02565 & 5/5 \\
x03 & 20,000 & 0.001429 & 0.02560 & 35/35 \\
x04 & 22,000 & 0.000833 & 0.02539 & 60/60 \\
x11 & 22,000 & 0.001000 & 0.02506 & 50/50 \\
}
\newcommand{\CThreeRowsRanking}{%
MiniLM & open32 & 25 & 191,620 & 99.99670\%--100.00000\% & 99.98121\% \\
MiniLM & shardac32 & 25 & 191,620 & 99.95378\%--100.00000\% & 99.64983\% \\
E5-small-v2 & open32 & 25 & 191,620 & 99.99340\%--100.00000\% & 99.92224\% \\
E5-small-v2 & shardac32 & 25 & 191,620 & 99.96038\%--100.00000\% & 99.44995\% \\
Qwen3 & open32 & 25 & 191,620 & 99.99340\%--100.00000\% & 99.98278\% \\
Qwen3 & shardac32 & 25 & 191,620 & 99.96368\%--100.00000\% & 99.65244\% \\
}
\newcommand{\CThreeRowsRelevance}{%
BEIR-4 & Recall & 24,297 & 0.507845 & 0.507845 & 0.507845 \\
FiQA & Recall & 1,566 & 0.562538 & 0.562538 & 0.562538 \\
MedQuAD & Known-answer Hit & 52,599 & 0.921633 & 0.921633 & 0.921633 \\
}
\newcommand{\CThreeRowsCertificate}{%
open32 & 574,071 & 99.86275\% & 756 & 33 & 0.00057\% & 0.01373\% \\
shardac32 & 572,902 & 99.65940\% & 1,636 & 322 & 0.00560\% & 0.03406\% \\
}
\newcommand{\CThreeRowsOrder}{%
open32 & 574,642 & 185 & 181 & 547 & 10 \\
shardac32 & 572,469 & 2,069 & 1,997 & 547 & 238 \\
}
\newcommand{\CThreeRowsProvenance}{%
0 & x03 control & 4,000 & 4 \\
0 & x05 & 10,000 & 1 \\
0 & x12 & 10,000 & 25 \\
0.25 & x05 & 10,000 & 5 \\
0.25 & x14 & 10,000 & 25 \\
0.5 & x05 & 10,000 & 5 \\
0.5 & x13 & 10,000 & 25 \\
0.75 & x05 & 10,000 & 5 \\
0.75 & x14 & 10,000 & 25 \\
1 & x02 & 14,000 & 1 \\
1 & x03 & 20,000 & 7 \\
1 & x04 & 22,000 & 12 \\
1 & x11 & 22,000 & 10 \\
}
\newcommand{\CThreeRowsIntervals}{%
x12 & 0 & 125 & 0 & 125 & 0 \\
x13 & 0.5 & 125 & 102 & 23 & 0 \\
x14 & 0.25 & 125 & 6 & 119 & 0 \\
x14 & 0.75 & 125 & 124 & 1 & 0 \\
}
\newcommand{\CThreeRowsFits}{%
Release specifications & 21 & 0 & 12 & 9 \\
Group-exclusion refits & 567 & 0 & 404 & 163 \\
Cell-mean refits & 15 & 0 & 15 & 0 \\
}
\newcommand{\CThreeRowsSlopes}{%
Anisotropy & $0.0068211$ & $0.0016148$--$0.0096303$ \\
TwoNN & $0.0106977$ & $-0.0133617$--$0.0401962$ \\
Hubness & $0.0010853$ & $-0.0049820$--$0.0041498$ \\
Within-stratum NMI & $0.0003523$ & $0.0000957$--$0.0004822$ \\
Within-stratum label agreement & $0.0004583$ & $0.0003265$--$0.0005796$ \\
}
\newcommand{\CThreeRowsTies}{%
Exact tie & 547 & 10 & 1.83\% & 238 & 43.51\% \\
Strict gap & 574,313 & 23 & 0.00400\% & 84 & 0.01463\% \\
}
\newcommand{\CThreeRowsCorpusloss}{%
BEIR-4 & 90,870 & 413 & 180 & 18 \\
FiQA & 9,720 & 2 & 0 & 0 \\
MedQuAD & 474,270 & 132 & 58 & 66 \\
}
\newcommand{\CThreeRowsReplrel}{%
\openctl & Strict gap & 23 & 22 & 1 & 0 & 0 & 1 & 0 & $0.000000$ \\
\openctl & Exact tie & 10 & 8 & 2 & 0 & 0 & 2 & 0 & $0.000000$ \\
\protectedarm & Strict gap & 84 & 81 & 3 & 1 & 0 & 2 & 0 & $-0.013514$ \\
\protectedarm & Exact tie & 238 & 140 & 98 & 5 & 5 & 88 & 0 & $0.000000$ \\
}
\newcommand{\CThreeRowsReplrelcorpus}{%
BEIR-4 & Strict gap & 18 & 17 & 1 & 1 & 0 & 0 & 0 & $-0.013514$ \\
BEIR-4 & Exact tie & 180 & 94 & 86 & 5 & 5 & 76 & 0 & $0.000000$ \\
FiQA & Strict gap & 0 & 0 & 0 & 0 & 0 & 0 & 0 & $0.000000$ \\
FiQA & Exact tie & 0 & 0 & 0 & 0 & 0 & 0 & 0 & $0.000000$ \\
MedQuAD & Strict gap & 66 & 64 & 2 & 0 & 0 & 2 & 0 & $0.000000$ \\
MedQuAD & Exact tie & 58 & 46 & 12 & 0 & 0 & 12 & 0 & $0.000000$ \\
}
\newcommand{\CThreeRowsReplrelenc}{%
\protectedarm & MiniLM & Strict gap & 14 & 14 & 0 & 0 & 0 & 0 & 0 & $0.000000$ \\
\protectedarm & MiniLM & Exact tie & 69 & 36 & 33 & 2 & 2 & 29 & 0 & $0.000000$ \\
\protectedarm & E5-small-v2 & Strict gap & 55 & 52 & 3 & 1 & 0 & 2 & 0 & $-0.013514$ \\
\protectedarm & E5-small-v2 & Exact tie & 78 & 48 & 30 & 3 & 3 & 24 & 0 & $0.000000$ \\
\protectedarm & Qwen3 & Strict gap & 15 & 15 & 0 & 0 & 0 & 0 & 0 & $0.000000$ \\
\protectedarm & Qwen3 & Exact tie & 91 & 56 & 35 & 0 & 0 & 35 & 0 & $0.000000$ \\
\openctl & MiniLM & Strict gap & 6 & 5 & 1 & 0 & 0 & 1 & 0 & $0.000000$ \\
\openctl & MiniLM & Exact tie & 2 & 0 & 2 & 0 & 0 & 2 & 0 & $0.000000$ \\
\openctl & E5-small-v2 & Strict gap & 15 & 15 & 0 & 0 & 0 & 0 & 0 & $0.000000$ \\
\openctl & E5-small-v2 & Exact tie & 3 & 3 & 0 & 0 & 0 & 0 & 0 & $0.000000$ \\
\openctl & Qwen3 & Strict gap & 2 & 2 & 0 & 0 & 0 & 0 & 0 & $0.000000$ \\
\openctl & Qwen3 & Exact tie & 5 & 5 & 0 & 0 & 0 & 0 & 0 & $0.000000$ \\
}
\newcommand{\CThreeRowsExample}{%
open32 & 0 & 15,808 \\
shardac32 & 1 & 15,785 \\
}
\newcommand{\PanelN}{30}
\newcommand{\PanelSeedN}{150}
\newcommand{\PanelStrict}{30}
\newcommand{\PanelRaw}{140}
\newcommand{\PanelLevelN}{5}
\newcommand{\PanelOpen}{30}
\newcommand{\PanelStored}{1}

\newcommand{\PanelMinimum}{0.0972}
\newcommand{\PanelMaximum}{0.3250}
\newcommand{\PanelLower}{0.0197}
\newcommand{\PanelFirst}{0}
\newcommand{\PanelLast}{18}
\newcommand{\BlockLow}{0.50353}
\newcommand{\BlockHigh}{0.52896}
\newcommand{\PanelSteps}{%
$0\to 0.25$ & 0.00169 & 0.04315 & 30 & 140 & 0 \\
$0.25\to 0.5$ & 0.01605 & 0.06442 & 30 & 150 & 0 \\
$0.5\to 0.75$ & 0.02991 & 0.09964 & 30 & 150 & 3 \\
$0.75\to 1$ & 0.04123 & 0.12613 & 30 & 150 & 18 \\
$0\to 1$ & 0.09716 & 0.32496 & 30 & 150 & 30 \\
}
\newcommand{\LayoutRows}{%
BEIR-4 & source & 2,732,358 & 386,769,478 & 0.70646\% & 4/4 & 0.50353 \\
BEIR-4 & topic & 2,733,540 & 344,208,868 & 0.79415\% & 4/4 & 0.50397 \\
FiQA & topic & 3,645,175 & 234,435,447 & 1.55487\% & 9/9 & 0.50777 \\
MedQuAD & source & 992,255 & 29,081,471 & 3.41198\% & 9/9 & 0.51706 \\
MedQuAD & topic & 991,444 & 17,116,500 & 5.79233\% & 9/9 & 0.52896 \\
}
\newcommand{\ChangeOpenLow}{0.09796}
\newcommand{\ChangeOpenHigh}{0.32690}
\newcommand{\ChangeProtectedLow}{-0.00425}
\newcommand{\ChangeProtectedHigh}{0.00377}
\newcommand{\ChangeProtectedAbs}{0.00425}
\newcommand{\SharedLow}{0.71\%}
\newcommand{\SharedHigh}{5.79\%}
\newcommand{\OutsideLow}{94.21\%}
\newcommand{\OutsideHigh}{99.29\%}
\newcommand{\PanelScenarios}{5}
\newcommand{\PanelCorpora}{3}
\newcommand{\PanelEncoders}{6}
\newcommand{\FiqaOpen}{0.0980}
\newcommand{\FiqaStored}{0.0008}
\newcommand{\FiqaDiff}{0.0972}
\newcommand{\ProtectedUp}{23}
\newcommand{\TinySeed}{20261201}
\newcommand{\TinyB}{3}
\newcommand{\TinyD}{4}
\newcommand{\TinyN}{9}
\newcommand{\TinyDraws}{32}
\newcommand{\TinyFirst}{5}
\newcommand{\TinySecond}{4}
\newcommand{\TinyPositive}{9}
\newcommand{\TinyNegative}{20}
\newcommand{\TinyWithin}{7}
\newcommand{\TinyBlocks}{4}
\newcommand{\TinyPad}{3}
\newcommand{\TinyO}{0.50390625}
\newcommand{\TinyZ}{0.330078125}
\newcommand{\TinyGap}{0.173828125}
\newcommand{\TinyOWins}{516}
\newcommand{\TinyZWins}{338}
\newcommand{\TinyTotal}{1024}
\newcommand{\RealStartO}{0.5023825}
\newcommand{\RealStartZ}{0.5053411875}
\newcommand{\RealEndO}{0.715437655}
\newcommand{\RealEndZ}{0.5003275875}
\newcommand{\RealStartN}{4,000}
\newcommand{\RealEndN}{20,000}
\newcommand{\PanelRows}{%
BEIR-4 & source & BGE & 0.0046 & 0.0397 & 0.0976 & 0.1972 & 0.3055 & 0.3044 & 0.0035 & 0.3009 & 0.2249 & 5 \\
BEIR-4 & source & E5-small-v2 & 0.0030 & 0.0356 & 0.1000 & 0.1852 & 0.2954 & 0.2920 & -0.0003 & 0.2923 & 0.2148 & 5 \\
BEIR-4 & source & GTR & 0.0018 & 0.0373 & 0.0998 & 0.1696 & 0.2625 & 0.2615 & 0.0008 & 0.2607 & 0.1847 & 5 \\
BEIR-4 & source & MiniLM & 0.0075 & 0.0134 & 0.0507 & 0.0988 & 0.1645 & 0.1607 & 0.0038 & 0.1570 & 0.0468 & 3 \\
BEIR-4 & source & Qwen3 & 0.0036 & 0.0283 & 0.0792 & 0.1553 & 0.2550 & 0.2540 & 0.0026 & 0.2514 & 0.1753 & 5 \\
BEIR-4 & source & WordLlama & -0.0010 & 0.0352 & 0.0929 & 0.1750 & 0.2688 & 0.2685 & -0.0013 & 0.2698 & 0.1938 & 5 \\
\addlinespace[3pt] BEIR-4 & topic & BGE & 0.0006 & 0.0379 & 0.1006 & 0.1994 & 0.3255 & 0.3269 & 0.0019 & 0.3250 & 0.2489 & 5 \\
BEIR-4 & topic & E5-small-v2 & -0.0001 & 0.0402 & 0.0995 & 0.1911 & 0.3090 & 0.3092 & 0.0001 & 0.3091 & 0.2316 & 5 \\
BEIR-4 & topic & GTR & 0.0004 & 0.0363 & 0.0975 & 0.1759 & 0.2798 & 0.2801 & 0.0006 & 0.2794 & 0.2034 & 5 \\
BEIR-4 & topic & MiniLM & -0.0011 & 0.0202 & 0.0618 & 0.1220 & 0.2029 & 0.2060 & 0.0020 & 0.2041 & 0.1002 & 5 \\
BEIR-4 & topic & Qwen3 & -0.0028 & 0.0306 & 0.0860 & 0.1689 & 0.2784 & 0.2838 & 0.0026 & 0.2812 & 0.2052 & 5 \\
BEIR-4 & topic & WordLlama & -0.0049 & 0.0334 & 0.0976 & 0.1861 & 0.2919 & 0.2953 & -0.0015 & 0.2968 & 0.2208 & 5 \\
\addlinespace[3pt] FiQA & topic & BGE & 0.0003 & 0.0094 & 0.0276 & 0.0757 & 0.1323 & 0.1350 & 0.0030 & 0.1320 & 0.0560 & 5 \\
FiQA & topic & E5-small-v2 & 0.0014 & 0.0059 & 0.0220 & 0.0573 & 0.0986 & 0.0980 & 0.0008 & 0.0972 & 0.0197 & 4 \\
FiQA & topic & GTR & -0.0016 & 0.0067 & 0.0291 & 0.0684 & 0.1247 & 0.1266 & 0.0003 & 0.1263 & 0.0503 & 4 \\
FiQA & topic & MiniLM & 0.0021 & 0.0104 & 0.0317 & 0.0773 & 0.1385 & 0.1371 & 0.0006 & 0.1364 & 0.0325 & 4 \\
FiQA & topic & Qwen3 & -0.0040 & 0.0148 & 0.0383 & 0.0853 & 0.1621 & 0.1638 & -0.0023 & 0.1661 & 0.0901 & 5 \\
FiQA & topic & WordLlama & -0.0014 & 0.0003 & 0.0218 & 0.0517 & 0.1015 & 0.1023 & -0.0005 & 0.1028 & 0.0268 & 2 \\
\addlinespace[3pt] MedQuAD & source & BGE & 0.0046 & 0.0311 & 0.0742 & 0.1261 & 0.1890 & 0.1855 & 0.0010 & 0.1845 & 0.1085 & 5 \\
MedQuAD & source & E5-small-v2 & 0.0012 & 0.0221 & 0.0637 & 0.1185 & 0.1849 & 0.1838 & 0.0001 & 0.1837 & 0.1062 & 5 \\
MedQuAD & source & GTR & 0.0041 & 0.0273 & 0.0688 & 0.1179 & 0.1839 & 0.1830 & 0.0032 & 0.1798 & 0.1038 & 5 \\
MedQuAD & source & MiniLM & -0.0038 & 0.0394 & 0.0871 & 0.1447 & 0.2165 & 0.2161 & -0.0042 & 0.2203 & 0.1164 & 5 \\
MedQuAD & source & Qwen3 & 0.0008 & 0.0294 & 0.0788 & 0.1392 & 0.2032 & 0.2027 & 0.0003 & 0.2025 & 0.1264 & 5 \\
MedQuAD & source & WordLlama & 0.0035 & 0.0287 & 0.0673 & 0.1147 & 0.1768 & 0.1743 & 0.0010 & 0.1733 & 0.0972 & 5 \\
\addlinespace[3pt] MedQuAD & topic & BGE & 0.0005 & 0.0138 & 0.0591 & 0.1292 & 0.2267 & 0.2273 & 0.0011 & 0.2263 & 0.1502 & 5 \\
MedQuAD & topic & E5-small-v2 & 0.0028 & 0.0215 & 0.0754 & 0.1628 & 0.2792 & 0.2784 & 0.0019 & 0.2765 & 0.2005 & 5 \\
MedQuAD & topic & GTR & 0.0013 & 0.0181 & 0.0667 & 0.1397 & 0.2415 & 0.2429 & 0.0027 & 0.2402 & 0.1642 & 5 \\
MedQuAD & topic & MiniLM & 0.0029 & 0.0091 & 0.0451 & 0.1025 & 0.1856 & 0.1851 & 0.0024 & 0.1827 & 0.1067 & 4 \\
MedQuAD & topic & Qwen3 & 0.0005 & 0.0080 & 0.0524 & 0.1168 & 0.2178 & 0.2164 & -0.0009 & 0.2173 & 0.1413 & 4 \\
MedQuAD & topic & WordLlama & 0.0046 & 0.0124 & 0.0472 & 0.1135 & 0.1978 & 0.1952 & 0.0020 & 0.1932 & 0.1172 & 5 \\
}
\newcommand{\PanelSeeds}{5}
\newcommand{\openref}{\texttt{open64}}
\newcommand{\openctl}{\texttt{open32}}
\newcommand{\protectedarm}{\texttt{shardac32}}

\title{How access assignments shape audits of protected vector search}
\author{Sergei Kurilenko\\[3pt]
\small Unaffiliated, Moscow, Russia\\[1pt]
\small \href{mailto:sergkurilenko@gmail.com}{\nolinkurl{sergkurilenko@gmail.com}}}
\date{}

\begin{document}
\maketitle

\begin{abstract}
A growing difference between open and protected scores in a vector search audit can arise because access permissions become easier to predict from the original embeddings. We show how to diagnose this ambiguity. Within each index release, we use identical document pairs from different blocks to evaluate how well each cosine score predicts shared access. We track the area under the receiver operating characteristic curve (AUC) in both representations as we permute policy assignments while preserving group sizes. Across \PanelN{} combinations of collection, policy rule and encoder, mean open AUC increased by \ChangeOpenLow{} to \ChangeOpenHigh{} from permuted to reference labels. The largest absolute change in mean protected AUC was \ChangeProtectedAbs. Simultaneous bounds for pair sampling distinguish every endpoint change in the difference from zero, yet none of the first steps. A separate test shows why coverage matters. When real rows are visible and each document has one policy, sharing a block identifies \SharedLow{} to \SharedHigh{} of same-policy pairs without false positives despite an overall AUC near one half. Finally, holding authorized candidates fixed isolates numerical changes in retrieval. The protected top ten changed membership in \ProtectedReplaced{} of \SearchEvaluations{} evaluations. Exact reference ties accounted for \TieShare{} of these changes.
\end{abstract}

\section{Introduction}
A hospital may assign access by specialty. Two cardiology documents can then be close in the original embedding space and subject to the same policy. If policy labels are shuffled, the same cosine score can lose most of its ability to predict shared access without any change to the embeddings. A stored score near chance has different implications in the two settings. After shuffling, the prediction task itself may already be difficult. With the original labels, a useful signal may be present in the open vectors but weak in the stored ones.

\paragraph{Which score changed?}
An auditor can compare how well open and protected cosine scores rank pairs of documents with a common policy above pairs with different policies. We use the area under the receiver operating characteristic curve (AUC) for this task. A widening gap between the two AUCs might suggest that protection became more effective. It can also arise because shared access became easier to predict in the open collection. To distinguish these readings we score exactly the same pairs in both representations within each release. We then track each AUC and their difference as we vary the association between text and policy labels while preserving group sizes.

\paragraph{Which pairs did the audit omit?}
An observer may also see which documents share a block. Where blocks contain a single policy, this fact resolves shared access for some pairs even if a cosine comparison between blocks gives little signal. We count the omitted pairs and report how often this separate decision rule identifies a positive pair without a false positive. This coverage can be small enough to leave the overall AUC close to one half.

\paragraph{Which search decisions changed?}
Retrieval can supply context for generation \citep{lewis}. If a relevant item is missing from a result list, it matters whether the item was ineligible or a numerical perturbation displaced it. A second audit holds the authorized candidate pool fixed. We check membership, order and changes in known positives, separating exact reference ties from positive cutoff gaps.

The contribution is a protocol for diagnosing what a score comparison measures. We apply it to Shard-AC, a mechanism introduced in a companion manuscript on storage snapshots and query tokens. Here the central evidence is how the two scores move across assignments, what the restriction to pairs from different blocks leaves out and when computations on the same eligible documents change a decision.

\section{Related work}
\label{sec:related}
\paragraph{Comparisons on the same documents.}
BEIR standardizes evaluation across retrieval tasks \citep{beir}. Filtered-DiskANN and ACORN study search that satisfies a predicate \citep{filtered,acorn}. We keep the eligible pool exhaustive so that a difference in the top ten cannot arise from graph traversal. \citet{ties} analyze relevance measures in the presence of ties. \citet{yang} examine changes in retrieval evaluation under low precision. Our diagnostic starts with the reference cutoff, including ties already present there, and tracks lost identifiers and changes in known positives separately.

\paragraph{What the store can observe.}
A disclosure model specifies what a protected search service may learn \citep{chase,fuller}. A stored snapshot and a query transcript give different observations \citep{snapshot}. Distance comparison under encryption \citep{dcpe} and organization-specific transformations such as Trans-RAG (Liu et al., \href{https://arxiv.org/abs/2604.09541}{arXiv:2604.09541}) have different goals. Nouyep, Puys and Salva (\href{https://arxiv.org/abs/2611.14061}{arXiv:2611.14061}) distinguish isolation from confidentiality. Kermarrec et al.\ (\href{https://arxiv.org/abs/2608.01192}{arXiv:2608.01192}) compare cryptographic approaches on a common retrieval workload. We study one classifier with a declared sampling law. A successful score can witness a difference between distributions \citep{lin}. Failure of the same score leaves other observations open.

\paragraph{What varying the labels adds.}
\citet[Table~5]{rotation} show that changing the class proportions in a training sample can affect the accuracy of a classifier on clear embeddings. We vary which documents share access before building each protected index, keeping policy sizes fixed. We then select eligible cross-block pairs under the new placement and score those same pairs in both representations. This comparison shows which score accounts for a wider AUC gap when the assignment changes.

\section{Tasks, assignments, and the system under audit}
\label{sec:benchmark}
\subsection{Collections and encoders}
The BEIR-4 collection combines SciFact, NFCorpus, ArguAna, and SCIDOCS with separate identifier (ID) namespaces \citep{beir}. FiQA supplies a single financial collection as distributed by BEIR. MedQuAD supplies a paired question--answer workload \citep{medquad}. A linked answer identifies one known positive. Other answers may also be relevant. Table~\ref{tab:corpora} distinguishes the full stored query collections from the evaluation cohorts. The corpora supply \StoredQueries{} stored queries and \CohortTotal{} distinct evaluation queries before cases repeat the cohorts. Cohort selection does not require a positive answer to be available.

\begin{table}[htbp]
\centering\small
\caption{Frozen task collections. The document column is the full search pool before filtering; the final two columns identify the retrieval evaluation cohort.}
\label{tab:corpora}
\begin{tabular}{lrrrl}
\toprule
Collection & Documents & Stored queries & Evaluation queries & Cohort \\
\midrule
\CThreeRowsCorpora
\bottomrule
\end{tabular}
\end{table}

During task construction, \MissingRefsBeir{} BEIR-4 judgment references and \MissingRefsFiqa{} FiQA references to absent document IDs were excluded; the FiQA documents had been omitted earlier because their text was empty. BEIR-4 retains \BeirZeros{} explicit zero grades. Cross-split text matches are marked rather than moved or deleted. These decisions precede the audited runs; there are no corresponding post-hoc exclusions from the reported evaluation counts. Exact-text groups are kept together when selecting the topic calibration subset; calibration documents remain in the retrieval pool. This is not a duplicate-sensitivity study.

The snapshot grid uses all-MiniLM-L6-v2 (MiniLM), E5-small-v2, BGE-small-en-v1.5 (BGE), Qwen3-Embedding-0.6B (Qwen3), GTR-T5-base (GTR), and WordLlama. Documents, query order, and access assignments are frozen and shared across encoders within a corpus. The single-membership retrieval comparison uses MiniLM, E5-small-v2, and Qwen3 with a separate open reference for each. Each comparison holds the encoder fixed. Differences across encoders can have many causes, including training and dimension.

\subsection{Policy and grant construction}
Write $M_i$ for document $i$'s membership set and $G_q$ for the grants of query $q$ after expanding inherited roles. The authorized pool is $E_q=\{i:M_i\cap G_q\ne\varnothing\}$. Memberships and grants are represented as sparse sets of policy indices. Grants are assigned using fixed scenario-specific random streams without relevance judgments or ranking information. Under single membership, each document has one source or topic label. Topic labels are obtained from a frozen text clustering pipeline (term frequency--inverse document frequency (TF--IDF), truncated singular value decomposition (SVD), and $k$-means), fitted on the hash-selected calibration rows before using judgments and without the evaluated embeddings. The five nondegenerate scenarios are source and topic for BEIR-4 and MedQuAD, and topic for FiQA. A source audit in FiQA would lack the different-policy class; the AUC there is undefined, not $1/2$.

For $N$ documents, the assignment parameter $\lambda$ sets the size of the subset within which we permute membership profiles, $\lfloor(1-\lambda)N\rfloor$. The subset is sampled independently of text; nested subsets at a fixed seed use the frozen permutation recipe. At $\lambda=1$ no assignments are changed; at $\lambda=0$ profiles are permuted over the corpus. Permuting whole profiles preserves sizes and, when profiles allow multiple labels, preserves intersections. The parameter is neither the realized fraction of unchanged labels nor a measured semantic association. The fully permuted control is counted once, not again under a separate random-policy alias.

\subsection{Shard-AC scoring path}
\label{sec:shardac}
The evaluated configuration groups documents within policies and packs them into $B$-row blocks, with padding for incomplete blocks. To explain the score scale, let $R$ contain lifted real rows $(e_i,1)$ for unit embeddings $e_i$ and zero rows for padding. With width $w=d+1+B$, scale $\alpha=4B$, and a block-specific orthogonal $H$, the ideal block is
\[
 Z=[R\ \ (\alpha I-RR^{\mathsf T})^{1/2}]H^{\mathsf T}.
\]
The square root is well-defined since $\|R\|_F^2\le 2B$. A token for query embedding $q$ is $H(q/2,1/2,0_B)^{\mathsf T}$, so block multiplication gives $(e_i\cdot q+1)/2$ on a real row in exact arithmetic. The evaluated dense implementation uses rotations from the QR factorization of Gaussian matrices with diagonal sign correction \citep{mezzadri}, stores rows in \texttt{float32}, and uses $B=128$ in the primary comparisons. This algebra explains the ideal score, not the finite-precision ranking or the security of a deployment. We evaluate a storage snapshot without tokens in one audit and honest token evaluation on authorized blocks in the other. We do not simulate unauthorized token issuance or hostile store behavior.

\paragraph{Ideal-model lemma (pair law and ranking).}
Fix the documents, their block placement, and the selected real rows before drawing the block rotations. If distinct blocks use independent Haar rotations on $O(w)$ and arithmetic is exact, the cosine law for a fixed cross-block pair depends only on $w$, not on whether the two policies agree. Also, on the same authorized candidate set, ideal token scores preserve the open order and its ties.

\emph{Proof.} The unrotated lifted and completed block has row Gram matrix $RR^{\mathsf T}+\alpha I-RR^{\mathsf T}=\alpha I$. Its normalized row, after a Haar rotation, is uniform on the unit sphere. For two distinct blocks the two unit rows are independent, hence their inner product has the same law for every eligible pair at fixed $w$. Separately, the positive affine map $x\mapsto (1+x)/2$ preserves comparisons and equality; the same tie rule then gives the same list. This pair-law argument averages over rotations; it does not give AUC $1/2$ for each fixed release or describe the joint observation of many rows and their block metadata. The ranking statement does not cover rounding, candidate omission, or different tie rules.

\section{Audit methods}
\label{sec:methods}
\subsection{Paired snapshot score}
For a fixed release, the target class is defined on distinct real document IDs: same assigned policy is positive, different policies is negative. Both classes are restricted to different blocks in the protected placement. This choice focuses the vector score audit on cross-block pairs. It excludes padding and does not test the within-block case, where two real documents have the same policy by construction. The open comparison uses \emph{the same} eligible pairs; it is a semantic reference for that pool, not an assumption that the observer can see open vectors. The evaluator uses the row correspondence solely to match comparisons. A constant-score control gives AUC $1/2$; it is not an evaluation of handles, block membership, layout, or any other metadata score.

We draw unordered pairs uniformly with replacement within each eligible class, retain repeated draws, and score each tuple in both arms by cosine similarity on the stored rows using \texttt{float64} arithmetic. AUC estimates the probability that a positive pair outscores a negative pair, giving half credit to ties. Conditional on a fixed release and score rule, the draws are independent within and between classes; the scores in a tuple remain paired. The comparisons between all positive and negative draws are not themselves independent observations.

Throughout, $D=A_{\rm open}-A_{\rm protected}$. Positive $D$ means that the open score better ranks positive above negative pairs on this pool. It is neither a decomposition of information nor a difference of total variation distances. Let $t$ be the total variation distance between the two class-conditional laws of a chosen observation, with a fixed score measurable in that observation. Applying the known AUC envelope \citep[Corollary~1]{lin} to the score and its reverse gives
\[
  |A-1/2|\le t-t^2/2,\qquad t\ge 1-\sqrt{1-2|A-1/2|}.
\]
This is a lower bound for an individual population AUC, not an inference from $\widehat D$. Even $A=1/2$ is compatible with completely distinct observation laws, for example when the score is constant.

For paired draws with $n$ per class, $\widehat D$ averages the difference of the two AUC kernels. The kernel lies in $[-1,1]$; Hoeffding's two-sample bound \citep[\S5b]{hoeffding} gives a one-sided radius $\sqrt{2\log(1/\alpha_s)/n}$ or two-sided radius $\sqrt{2\log(2/\alpha_s)/n}$ at release-level error budget $\alpha_s$. For the prespecified one-sided null $D\le0$, rejection requires exceeding the radius strictly. Two-sided intervals are clipped to $[-1,1]$. Each original Bonferroni family retains its denominator. Conditional coverage concerns repeated pair sampling on the fixed releases, not generalization across keys, corpora, encoders, or release processes.

\paragraph{Pairs omitted by the cross-block audit.}
Let $n_p$ be the size of policy $p$. Packing full blocks before a final partial block excludes $\lfloor n_p/B\rfloor\binom B2+\binom{n_p\bmod B}{2}$ positive pairs. Write $\rho$ for the sum of these counts divided by $\sum_p\binom{n_p}{2}$. A policy contributes eligible positive pairs exactly when $n_p>B$. Table~\ref{tab:coverage} gives the counts for the reference and permuted assignments, which share these sizes.

\paragraph{A control using block membership.}
Suppose each real document has one policy and the observer recognizes real rows and block boundaries. Now sample uniformly within each class over \emph{all} distinct document pairs. The indicator of a shared block always scores zero on a negative pair. A positive pair scores one with probability $\rho$ and ties otherwise. With half credit for ties its population AUC is $\rho+(1-\rho)/2$. At the threshold that flags a shared block, the true positive rate is $\rho$ and the false positive rate is zero. We report both the coverage and the AUC because the latter averages over many unresolved pairs. This score uses all real pairs. Subtracting its AUC from the cross-block cosine AUC would mix two populations.

\begin{table}[!htb]
\centering\small
\caption{Positive pairs at $B=128$. Active policies contribute at least one cross-block positive pair. The last column scores shared blocks over the full pair population}
\label{tab:coverage}
\setlength{\tabcolsep}{4pt}
\begin{tabular}{llrrrrr}
\toprule
Collection & Rule & Excluded & All positive & Excluded share & Active & Block AUC\\
\midrule
\LayoutRows
\bottomrule
\end{tabular}
\end{table}

\subsection{Comparing assignment levels}
\label{sec:matched}
The retrospective panel crosses \PanelScenarios{} policy scenarios on \PanelCorpora{} collection configurations with \PanelEncoders{} encoders. The \PanelN{} combinations reuse collections, labels and encoders. They are not independent corpus replications. For each combination we compare \PanelLevelN{} levels, weighting the same seed labels equally at each level. Let $O$ and $P$ denote the mean open and protected AUCs at one level. The change from level $i$ to level $j$ is
\[
 (O_j-P_j)-(O_i-P_i)=(O_j-O_i)-(P_j-P_i).
\]
Reporting both terms allows the same contrast to be interpreted against the difficulty of the open task.

\paragraph{What is matched.}
Within a release the very same accepted pairs supply both scores. Across levels, the benchmark uses separate streams for drawing positive pairs, drawing negative pairs and generating policy keys. Their derivation depends on the experimental series and, for series spanning levels, on the level. A repeated seed label therefore fixes neither the keys nor the sampled pairs across levels. Changes in labels and block placement can also change pair eligibility. The comparison describes these fixed releases and cannot isolate the effect of assignment with keys held fixed.

\paragraph{Simultaneous bounds for the fixed releases.}
Let $M=\SnapshotReleases$ and $\alpha=0.05$. For each release, use its own sample size $n$ per class and clip the interval with radius
\[
 r_n=\sqrt{2\log(2M/\alpha)/n}
\]
around $\widehat D$ to $[-1,1]$. To see why this works, randomly permute the negative draws and average the kernel difference over the $n$ matched positions. For each fixed permutation these are independent terms in $[-1,1]$. Averaging over permutations gives the full two-sample statistic. By Jensen's inequality its centered exponential moment is bounded by that of the matched average. Hoeffding's bound thus gives two-sided error probability at most $2\exp(-nr_n^2/2)$ \citep{hoeffding}. A union bound covers all releases with probability at least $1-\alpha$ under repeated pair sampling.

On this event, subtract the mean upper endpoint at the earlier level from the mean lower endpoint at the later level to bound the change from below. Interchanging upper and lower endpoints gives the upper bound. Neither operation requires independence across releases or levels. The simultaneous coverage is conditional on the fixed releases. They give no sampling guarantee for new seeds or collections. This retrospective family is separate from the original decisions and from intervals for the protected AUC alone.

\subsection{Exhaustive authorized retrieval}
The reference (\openref) is a \texttt{float64} dot product on stored document and query embeddings for the given encoder. It is a numerical reference for two arms. We use a separate open \texttt{float32} control (\openctl) and the protected \texttt{float32} path (\protectedarm) using the stock protection, token, and block score routines. The evaluator verifies that the real rows cover the authorized pool, removes padding, and orders by descending native score, breaking exact ties by ascending original string ID before truncation. This uses a common exhaustive selector, not the mechanism's stock \texttt{search()} method or an approximate nearest neighbor index.

We report the mean fraction of reference IDs retained in each list and separately count exact ordered lists. For the single-membership cases, the engineering criterion is mean set overlap of at least \OverlapTarget{} in \emph{each case}, checked before rounding. It is not a per-query guarantee or an equivalence test. The open control quantifies a different arithmetic comparison. Subtracting its losses from protected losses would not isolate the effect of protection.

Judgment availability is a separate endpoint. We report conditional Recall@10 for BEIR-4 and FiQA using known positive documents in $E_q$ as the denominator for recall, and known-answer Hit@10 for MedQuAD. Conditional metrics are computed only when the authorized pool contains a known positive. Queries without one remain in the ranking audit; they are not assigned zero conditional relevance. Neither these conditional results nor numeric fidelity estimate quality on unauthorized candidates.

\subsection{A set certificate from the score gap and error}
\label{sec:certificate}
For one query with $n>k$ distinct authorized IDs, let $a_i,b_i$ be aligned finite reference and comparison scores on a common scale, and $\epsilon=\max_{i\in E_q}|b_i-a_i|$. Let $a_{(j)}$ be the reference score at rank $j$, $L$ the number of lost reference top-$k$ IDs, and $r=\min(k,n-k)$. For $1\le m\le r$ put $G_m=a_{(k-m+1)}-a_{(k+m)}$. When $L\ge m$, at least one lost ID $i$ is at reference rank at most $k-m+1$ and at least one added ID $j$ is at rank at least $k+m$. Since $b_j\ge b_i$ even at a tie, $G_m\le a_i-a_j\le 2\epsilon$. Thus
\begin{equation}
 L\le U=\#\{m:1\le m\le r,\ G_m\le 2\epsilon\}.
 \label{eq:bound}
\end{equation}
The gaps are nondecreasing, so $G_1>2\epsilon$ certifies the set but not the order. Equality does not certify even the set. If the pool equals the requested set size, membership is trivial; a too-short or different pool is not covered by this comparison. Measuring error only on the returned items would miss candidates that could displace them.

For the protected arm we compare $b_i=2s_i-1$ in binary64 with the reference, where $s_i$ is the native score. Sorting by $s_i$ keeps $b_i$ nonincreasing even if the transform introduces ties. Assume finite represented scores, correctly rounded binary64 subtraction with gradual underflow and no overflow, including when doubling a bound. An exact difference lies between the floating-point neighbors of its rounded value. Distinct represented values differ by at least the smallest positive subnormal, so a zero difference is exact. We step a computed gap one representable number down, clipping at zero, and the nonzero maximum absolute error one number up. Thus $G_m^-\le G_m$ and $\epsilon^+\ge\epsilon$. Doubling is exact under the stated conditions. This bounds differences between the represented scores. It does not bound the error of computing the scores themselves.

By Eq.~\eqref{eq:bound}, $L\ge m$ implies $G_m^-\le2\epsilon^+$. For any fixed $\tau\ge0$ such a query belongs to $\{G_m^-\le2\tau\}\cup\{\epsilon^+>\tau\}$. We count both events as false when $m>r$, for which $m$ losses are impossible. The denominator includes the full cohort. Counting the union requires no independence assumption.

\paragraph{Use of artificial intelligence.}
OpenAI language models assisted with literature searches, translating and typesetting the manuscript.

\section{Results}
\label{sec:results}
\subsection{Predictability on matched snapshot pairs}
\label{sec:snapshot-results}
Table~\ref{tab:grid} covers the dense-QR, single-membership comparisons. A cell fixes the corpus, scenario, encoder and $\lambda$. Its mean weights the releases equally. At the reference assignments, mean open AUC ranges over \OpenAucReference. Under full permutation it ranges over \OpenAucPermuted. Protected means stay near $1/2$ at both endpoints. Extrema across cells need not come from the same encoder or collection. Section~\ref{sec:response} therefore compares levels within each combination.

\begin{table}[htbp]
\centering\small
\caption{Range of cell means in the comparable snapshot grid. Means use equal release weights, not pooled pair scores. Appendix~\ref{app:series} records the original series and pair budgets.}
\label{tab:grid}
\begin{tabular}{crrrr}
\toprule
$\lambda$ & Cells & Open AUC & Protected AUC & $D$ \\
\midrule
\CThreeRowsGrid
\bottomrule
\end{tabular}
\end{table}

The four original confirmatory families at $\lambda=1$ each reject every release-specific null (Table~\ref{tab:confirmatory}). This supports lower protected cosine AUC on the audited pools, not a single test over the combined grid. At intermediate levels, intervals distinguish contrasts that are resolved under their original budgets from those that remain inconclusive. Appendix~\ref{app:series} reports interval counts for the additional encoders. Containing zero is not evidence of equivalent AUC. No comparison establishes that policy membership is inaccessible by a different observation or score.

As a separate retrospective analysis, we bound the protected AUC itself for the \SnapshotReleases{} fixed releases. Its tie-aware kernel lies in $[0,1]$, so the two-sample Hoeffding radius is $\sqrt{\log(2M/\alpha)/(2n)}$ for $n$ draws per class, family size $M$, and family error budget $\alpha$; intervals are clipped to $[0,1]$. Bonferroni gives at least \ProtectedAucCoverage{} simultaneous coverage conditional on the fixed releases, without assuming independence between releases. Release estimates span \ProtectedAucPoints; \ProtectedAucInclusion{} intervals contain $1/2$. The smallest lower endpoint and largest upper endpoint are \ProtectedAucEnvelope. This envelope summarizes the release intervals; it is not an interval for a pooled AUC or evidence of equivalence. These intervals were added after the audits and do not alter the original contrast tests.

\begin{table}[htbp]
\centering\small
\caption{Prespecified one-sided families at $\lambda=1$. The threshold is a strict lower cutoff on $\widehat D$ for rejection, using the original per-release error budget. Family decisions use the unrounded thresholds.}
\label{tab:confirmatory}
\begin{tabular}{lrrrr}
\toprule
Series & Draws per class per release & $\alpha_s$ & Threshold & Rejections \\
\midrule
\CThreeRowsConfirmatory
\bottomrule
\end{tabular}
\end{table}

\subsection{Which score accounts for the change?}
\label{sec:response}
\begin{figure}[!htb]
\centering
\includegraphics[width=\linewidth]{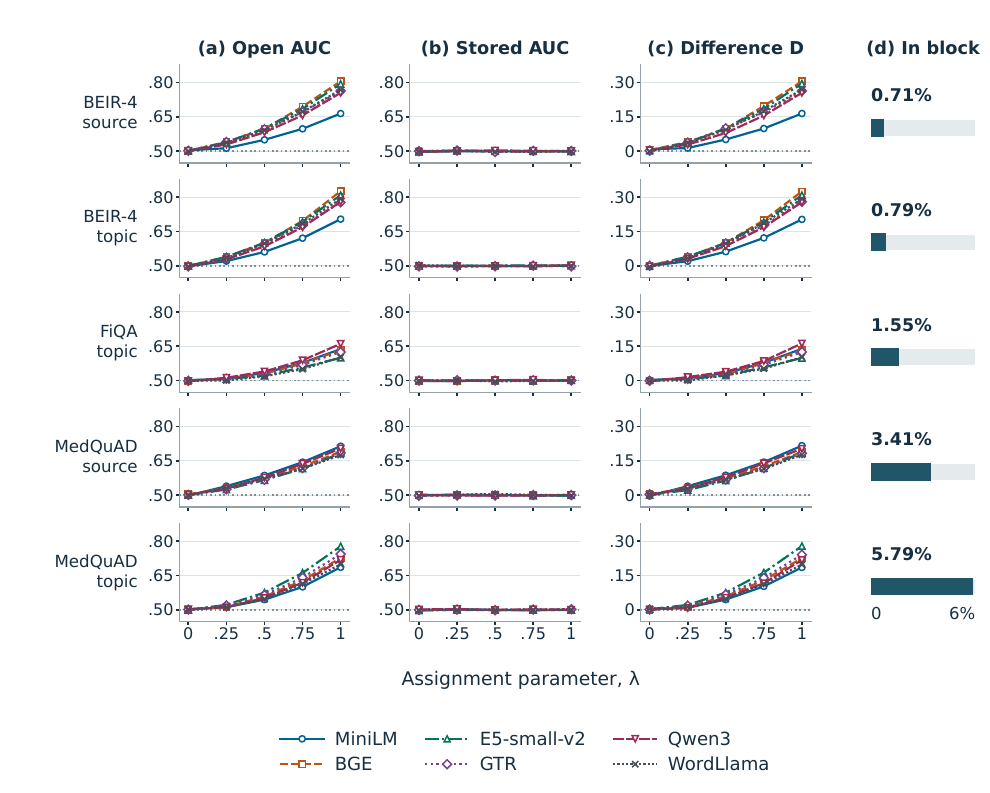}
\caption{Means over fixed seeds by collection and policy rule. Panels (a) and (b) show open and protected cosine AUC on identical cross-block pairs within a release. Panel (c) subtracts (b) from (a). Lines join encoder means from full permutation to reference labels. The dotted baselines mark chance AUC or zero difference. Bars in (d) give the share of all same-policy pairs in a common block on a separate percentage scale}
\label{fig:matched}
\end{figure}

In Fig.~\ref{fig:matched}, returning from permuted to reference labels raises mean open AUC by \ChangeOpenLow{} to \ChangeOpenHigh. Changes in the protected mean range from $\ChangeProtectedLow$ to $\ChangeProtectedHigh$. The smallest open increase exceeds the largest absolute change in the protected mean. Appendix~\ref{app:series} gives both terms for each combination.

\paragraph{What would a single curve suggest?}
On FiQA with topic assignments and E5-small-v2, mean open AUC rose by \FiqaOpen{} and mean protected AUC rose by \FiqaStored. The gap in panel (c) widened by \FiqaDiff. Inferring a decline in protected AUC from this gap would reverse the direction of its estimated change. Both point estimates rose in \ProtectedUp{} of \PanelN{} endpoint comparisons. The intervals for the difference cannot establish equivalence of protected AUCs.

\paragraph{Which changes are resolved?}
The open mean rises at every step in \PanelOpen{} of \PanelN{} combinations, the protected mean in \PanelStored{}, and the difference in \PanelStrict. For a single seed the difference rises throughout in \PanelRaw{} of \PanelSeedN{} profiles. Endpoint increases span \PanelMinimum{} to \PanelMaximum{} (Table~\ref{tab:steps}). The smallest simultaneous lower bound is \PanelLower. On the first step \PanelFirst{} of \PanelN{} lower bounds exceed zero, compared with \PanelLast{} on the last. The intervals do not establish monotonicity at intermediate levels.

\paragraph{What would the cross-block score miss?}
Under the assumptions of Table~\ref{tab:coverage}, shared blocks identify \SharedLow{} to \SharedHigh{} of positive pairs without error. The remaining \OutsideLow{} to \OutsideHigh{} go undetected. This certainty on flagged pairs coexists with an AUC of \BlockLow{} to \BlockHigh{} on the full pair population.

\begin{table}[!htb]
\centering\small
\caption{Changes in open minus protected AUC. Min and max summarize mean changes across \PanelN{} combinations. The next two columns count positive changes across combinations and individual seed comparisons. The last counts combinations with simultaneous lower bound above zero (Section~\ref{sec:matched})}
\label{tab:steps}
\setlength{\tabcolsep}{5pt}
\begin{tabular}{lrrrrr}
\toprule
$\lambda$ & Min & Max & Means ($\PanelN$) & Seeds ($\PanelSeedN$) & Resolved ($\PanelN$)\\
\midrule
\PanelSteps
\bottomrule
\end{tabular}
\end{table}

\subsection{Authorized ranking fidelity and judgment availability}
\label{sec:retrieval-results}
In the single-membership search at $\lambda=1$, \PassedCases{} of \SearchCases{} fixed cases meet the mean overlap target. All arms score the same authorized documents for a query. Table~\ref{tab:ranking} gives the range of case means and the pooled fraction of exactly ordered lists within each encoder and arm. A case is a corpus, scenario, encoder, assignment level, and seed. The cases repeat \CohortTotal{} distinct queries. MedQuAD contributes \MedquadWeight{} of the evaluations. Even when mean set overlap is near one, exact order agreement can be lower.

\begin{table}[htbp]
\centering\small
\caption{Single-membership ranking compared with each encoder's own \openref{} lists. The overlap range uses case means; the exact-order column sums matches and divides by the number of query evaluations within that row.}
\label{tab:ranking}
\begin{tabular}{llrrrr}
\toprule
Encoder & Arm & Cases & Evaluations & Mean overlap range & Exact order \\
\midrule
\CThreeRowsRanking
\bottomrule
\end{tabular}
\end{table}

Across the \SearchEvaluations{} evaluations, \AvailablePositive{} have an authorized known positive, \BlockedPositive{} have a known positive but none authorized, and \AbsentPositive{} lack a retained positive judgment. Table~\ref{tab:relevance} summarizes relevance on the first group only, weighting each included evaluation equally within a corpus. Imposing the same grants on all arms keeps these counts fixed. Similar conditional averages do not imply identical lists or per-query metrics. Recall and known-answer Hit are not combined into a global effectiveness score.

\begin{table}[htbp]
\centering\small
\caption{Observed conditional metrics at rank 10. The cohort in this table is the subset with a known eligible positive, not the full ranking cohort. Values are rounded.}
\label{tab:relevance}
\begin{tabular}{llrrrr}
\toprule
Corpus & Metric & Evaluations & \openref & \openctl & \protectedarm \\
\midrule
\CThreeRowsRelevance
\bottomrule
\end{tabular}
\end{table}

\subsection{How informative is the set certificate?}
\label{sec:stability-results}
A replay uses the same cases, cohorts, grants, key streams, and tie rule as the single-membership ranking audit, and reproduces its availability, workload, ranking, gap and error diagnostics, and conditional relevance aggregates. It adds joint counts of the gap, score error, and loss for each query rather than inferring joint behavior from separate quantiles. The replay adds no independent release sample.

Table~\ref{tab:certificate} uses \SearchEvaluations{} query evaluations and \SearchSlots{} reference positions per arm. In the protected scan the set certificate rate ranges from \ProtectedCertRange{} across cases. The replacement rate is \ProtectedReplacedRate{} across evaluations. Most inconclusive certificates occur without actual loss; an inconclusive certificate is not a prediction of a replacement. No evaluation has $L>U$ and the observed maximum $U$ is \StabilityMaxU. This checks the implementation on these inputs and does not bound the maximum in other settings. Table~\ref{tab:order} shows how order changes even with a certified set, and distinguishes exact reference cutoff ties from loss.

\begin{table}[htbp]
\centering\small
\caption{Set certificates and replacements. The first four numeric columns concern query evaluations. The final two concern positions: $\sum L$ and $\sum U$ divided by the number of reference slots.}
\label{tab:certificate}
\begin{tabular}{lrrrrrr}
\toprule
& \multicolumn{2}{c}{Certified set} & No cert., & At least & \multicolumn{2}{c}{Missing positions} \\
\cmidrule(lr){2-3}\cmidrule(lr){6-7}
Arm & Count & Share & no loss & one loss & Observed & Upper bound \\
\midrule
\CThreeRowsCertificate
\bottomrule
\end{tabular}
\end{table}

\begin{table}[htbp]
\centering\small
\caption{Ordered-list and tie diagnostics. ``Order only'' means unchanged membership with changed order; a cutoff tie is exact equality of the two reference scores across the cutoff.}
\label{tab:order}
\begin{tabular}{lrrrrr}
\toprule
& Exact & Order & Order only, & Cutoff & Tie with \\
Arm & lists & only & certified set & ties & loss \\
\midrule
\CThreeRowsOrder
\bottomrule
\end{tabular}
\end{table}

Exact reference ties account for \TieFrequency{} of evaluations and \TieShare{} of protected replacements (Table~\ref{tab:ties}). The protected scan changes the set in \ProtectedTiedRate{} of evaluations at a tie and \ProtectedStrictRate{} at a strict gap. Table~\ref{tab:loss-by-corpus} also separates the corpora. The open control changes some sets in both strata.

\paragraph{Which replacements matter under the available judgments?}
The replay classifies each replacement by the presence of an authorized known positive ($P=1$) and by its effect on conditional relevance (Table~\ref{tab:repl-relevance} and Appendix~\ref{app:repl-enc}). All prior aggregates matched byte for byte. In the protected arm, \ReplMultiLoss{} evaluations lost more than one reference identifier. Of the \StrictLosses{} replacements at a strict gap, \StrictNoPos{} had no authorized known positive. Of the remaining \StrictWithPos{}, \StrictDecrease{} lowered conditional recall (BEIR-4, topic assignment, E5-small-v2, change \StrictDiffSum) and \StrictUntouched{} left the known positives unchanged.

Among \TieLosses{} protected replacements at ties, \TieWithPos{} had an eligible known positive. There were \TieDecrease{} decreases and \TieIncrease{} increases. Their pooled difference sum of \TieDiffSum{} conceals changes in individual queries. In the open control, the \OpenStrictLosses{} strict-gap and \OpenTieLosses{} exact-tie replacements produced \OpenPosChanges{} changes in known authorized positives. A document without a positive judgment may still be relevant. The counters describe repeated evaluations of fixed cohorts.

\begin{table}[htbp]
\centering\small
\caption{Evaluations with a top-10 replacement by reference cutoff. Both arms use the corresponding row's evaluation count as denominator.}
\label{tab:ties}
\begin{tabular}{lrrrrr}
\toprule
& & \multicolumn{2}{c}{\openctl} & \multicolumn{2}{c}{\protectedarm} \\
\cmidrule(lr){3-4}\cmidrule(lr){5-6}
Reference cutoff & Evaluations & Count & Rate & Count & Rate \\
\midrule
\CThreeRowsTies
\bottomrule
\end{tabular}
\end{table}

\begin{table}[htbp]
\centering\small
\caption{Protected replacements by collection. Each strict-gap denominator is the evaluation count minus the reference ties.}
\label{tab:loss-by-corpus}
\begin{tabular}{lrrrr}
\toprule
Corpus & Evaluations & Reference ties & Replacements at ties & At strict gaps \\
\midrule
\CThreeRowsCorpusloss
\bottomrule
\end{tabular}
\end{table}

\begin{table}[htbp]
\centering\small
\setlength{\tabcolsep}{4.5pt}
\caption{Known-positive changes by arm and cutoff for \SearchCases{} cases. Each replacement lost one ID. The lower block splits the protected arm by collection. For queries with an authorized known positive ($P=1$), the columns count decreases (Dec.), increases (Inc.), swaps involving no known positive (Unt.) and exchanges between known positives (Swap). The final column sums changes in the conditional metric}
\label{tab:repl-relevance}
\begin{tabular}{llrrrrrrrr}
\toprule
Scope / arm & Cutoff & Repl. & $P=0$ & $P=1$ & Dec. & Inc. & Unt. & Swap & Diff.\ sum \\
\midrule
\CThreeRowsReplrel
\midrule
\multicolumn{10}{l}{\emph{Protected arm (\protectedarm) by collection}} \\
\CThreeRowsReplrelcorpus
\bottomrule
\end{tabular}
\end{table}

Figures~\ref{fig:open-tails} and \ref{fig:protected-tails} compare the tails of $L$ and $U$ by scenario on a common scale. Figure~\ref{fig:thresholds} separates the small-gap and large-error conditions in the threshold bound for $m=1$ on the prespecified \TauCount{}-point grid. A small threshold can make the error event common; a large one can make the gap event common. The union is counted directly, not by multiplying marginal probabilities. These curves do not select a threshold or provide an error budget for new queries.

\subsection{Scope checks and exploratory geometry}
On \BlockTriples{} matched MiniLM block-size triplets, the intervals for the protected contrasts against the newly scored $B=128$ branch all contain zero (\BlockZeroIntervals). The common pair pool is defined using the $B=256$ placement. This is not an equivalence result. On a separate MiniLM comparison, the Trans-RAG reference implementation has empirical cosine AUC one in \AltPerfect{} comparisons on Shard-AC's cross-block pool. The intervals for $A_{\rm Trans\text{-}RAG}-A_{\rm Shard\text{-}AC}$ all lie above zero (\AltPositiveIntervals). Perfect sample AUC means separation of the sampled positive and negative pair scores within those cases; it establishes neither full-pool separation nor a common threshold. Liu et al. report perfect same-organization purity among the twenty nearest transformed neighbors in their evaluation (Table~2 of \href{https://arxiv.org/abs/2604.09541}{arXiv:2604.09541}). Their metric describes neighborhood composition; ours compares pair-score distributions. Together they illustrate how organization-specific geometry can make neighbor lists organization-homogeneous and membership more distinguishable by a score. Neither statistic verifies access enforcement, and the two mechanisms' observable metadata are not matched.

The MiniLM hierarchy audit takes one global list over the union of authorized leaves. The mean-overlap target is met in every leaf, group, or root stratum (\HierarchyPass), with the root serving as a full-access control. Under overlapping memberships, a physical row is stored per membership, but selection counts original IDs only once. This audit grants one policy per query. Across its \OverlapEvaluations{} evaluations, \SecondaryOnly{} have an eligible known positive only via a secondary label. Tensor bytes increase by \StorageGrowth{} over the computed primary-only control, not an estimate of peak memory or latency. These different access scenarios are not added to the primary snapshot grid.

An exploratory analysis considers open-vector anisotropy, TwoNN dimension \citep{twonn}, nearest-neighbor hubness \citep{hubness}, and the alignment of assigned labels with frozen topics. The analysis reuses the snapshot and retrieval aggregates separately. No mixed-model coefficient satisfies the acceptance rule; this is a model-diagnostics result, not an estimate of zero effect. For retrieval, every tested descriptive slope has both signs among its group-exclusion refits (\RetrievalSlopeSigns). These checks do not validate a predictor for new corpora. Appendix~\ref{app:geometry} gives the fit accounting and documents the descriptive signs retained for the snapshot contrast.

\section{Limitations and reproducibility}
\label{sec:limits}
\paragraph{Observation and threat scope.}
The snapshot comparison tests a fixed score on a declared pair population. Source and topic assignments are controlled scenarios. Their frequencies need not represent access rights in an organization. The block control assumes visible real rows. These tests leave open the effects of other metadata, cluster recovery, adaptive scoring, outside information, cross-release linkage and query traffic. They cannot establish policy confidentiality or token isolation. The Trans-RAG comparison is a scope check. It matches the score and pair population without establishing a common security model. We have no cryptographic comparison under a common disclosure and authorization contract. The Shard-AC grid covers the declared single-membership slice.

\paragraph{Retrieval and generalization.}
The scan removes ANN candidate selection from the comparison, checks an honest scoring path, and does not measure end-to-end latency, adversarial tampering, relevance outside the authorized pool, or generation quality. The margin certificate is conditional on error measured exhaustively for the same query and pool. Even with identical membership, downstream generation could be affected by order. Results with the fixed cohorts, encoder implementations and key streams do not estimate a population over those choices. We did not independently measure robustness to duplicated text or interpret neighborhood statistics as explanations of numerical error.

\paragraph{Reproducibility.}
Appendix~\ref{app:pair} describes the paired audit in the computational supplement and its check against saved MedQuAD results. Appendix~\ref{app:recipe} describes the separate ranking workload. For the full panel the archive starts from release summaries. It cannot validate every original draw or rerun all retrieval queries.

\section{Conclusion}
An audit should report what a fixed score predicts on the original data, what it predicts on the same pairs after protection, and what the sampling rule excludes. In this panel the rise in the AUC difference came predominantly from the open score. A visible shared block disclosed common access for a small fraction of positive pairs even though its overall AUC was close to chance. In the retrieval audit, holding eligibility fixed exposed the concentration of replacements at exact reference ties. A decision about shared access, a score over all pairs and a top-ten set answer different questions.

\section*{Statements and Declarations}
\paragraph{Funding.} The author received no funding for this work.
\paragraph{Competing interests.} The author declares no financial or non-financial competing interests.
\paragraph{Author contributions.} The sole author designed the study, developed the analysis, evaluated the results and prepared the manuscript.
\paragraph{Ethics and consent.} The study reused existing datasets. It recruited no participants and collected no new participant data. Ethics approval and consent to participate or publish were not required.
\paragraph{Data availability.} the computational supplement contains the release summaries and retrieval counts underlying the tables and figures. The source collections are available through \href{https://github.com/beir-cellar/beir}{BEIR} \citep{beir} and the \href{https://github.com/abachaa/MedQuAD}{MedQuAD repository} \citep{medquad} under their respective terms. The archive excludes source texts, document and query identifiers, embeddings and model weights.
\paragraph{Code availability.} The scripts in the computational supplement reproduce the tables and figures from the summaries. The paired example runs on synthetic inputs. Exact replay of the two MedQuAD endpoints requires the original embedding and assignment arrays, which are not distributed. The archive includes their checksums.

\paragraph{Computational supplement.} The \texttt{anc/} directory in the arXiv source contains aggregate results, verification and plotting scripts, and a runnable paired audit of open and protected cosine scores on synthetic documents.

\appendix
\section{A runnable paired audit}
\label{app:pair}
Run \texttt{python -I -B example/pair\_audit.py} from the extracted \texttt{anc/} directory with NumPy and cryptography installed. The script generates \TinyN{} normalized synthetic vectors in dimension \TinyD{} from the original pilot stream (seed \TinySeed). The two policies have \TinyFirst{} and \TinySecond{} documents. Capacity \TinyB{} gives \TinyBlocks{} separately rotated blocks with \TinyPad{} padding rows. The script enumerates all pairs of distinct real rows to check the eligible classes. Excluding \TinyWithin{} within-block pairs leaves \TinyPositive{} positives and \TinyNegative{} negatives.

The program samples \TinyDraws{} pairs per class with replacement and scores each accepted pair in both representations. Among \TinyTotal{} positive--negative comparisons there are \TinyOWins{} strict wins in the open arm and \TinyZWins{} in the protected arm, with no ties. Direct enumeration and sorted ranks give the same AUCs, \TinyO{} and \TinyZ{}, hence $\widehat D=\TinyGap$. The comparison count is not an independent sample size. This example checks the calculation and contributes no release to the panel.

\paragraph{Check against archived scores.}
Using the same script with the original MedQuAD MiniLM document matrix and source assignments, we replayed the two x03 endpoints at seed \TinySeed. With \RealStartN{} draws per class under full permutation the open and protected AUCs were \RealStartO{} and \RealStartZ. With \RealEndN{} per class at the reference assignment they were \RealEndO{} and \RealEndZ. Both pairs of AUCs and the proposal and repetition counts matched the saved records. This is one seed. Appendix~\ref{app:series} reports means over seeds. The optional replay mode checks the supplied arrays against the archived hashes. The synthetic example needs no external data.

\clearpage
\section{Authorized ranking on MedQuAD with MiniLM}
\label{app:recipe}
\paragraph{Data and embeddings.} Use the pinned MedQuAD source release (\href{https://github.com/abachaa/MedQuAD}{source files}):\par \noindent Git revision \texttt{577bd37b96c02d1833b2c9eed2de9f96964e96cb}. The upstream collection count includes subsets for which the repository omits answers. Traverse numbered source directories and their XML files in sorted order. Skip XML files with DTD or entity declarations or parse errors. For each \texttt{QAPair}, read the question and answer text, collapse whitespace, and require both to be nonempty. Keep the first record for each distinct normalized answer text across sources, retaining that record's question and source. The paired ID is the first 16 hex digits of the SHA-256 of the UTF-8 pipe-joined source name, XML root ID (or file stem), question ID (or empty string), and normalized question. This yields \ExampleQueries{} answer documents and the same number of paired queries. The difference from the upstream count is not a deduplication count. Encode the retained answers and questions separately in file order with \texttt{all-MiniLM-L6-v2}, public revision \nolinkurl{1110a243fdf4706b3f48f1d95db1a4f5529b4d41}: configured pooling, no query prompt, at most 256 tokens, normalized \texttt{float32} outputs, batch size 64. The reference values in Table~\ref{tab:example} use the original frozen arrays, not freshly computed embeddings.

\paragraph{Policies and scores.} Use one policy per retained source directory, in sorted source order, without permutation ($\lambda=1$). For seed \ExampleSeed{}, draw one grant per query in saved order, uniformly over the policy indices. The grant generator is NumPy's \texttt{default\_rng}, seeded by treating the SHA-256 digest of the UTF-8 string below as four little-endian unsigned 64-bit words; draw with \texttt{integers(P, size=N, dtype=int32)} for $P$ policies and $N$ queries.
\begin{verbatim}
C3-BENCH|medquad|full|query-role|source|20261201
\end{verbatim}
Use the dense-QR scoring path in Section~\ref{sec:shardac} and one Basic Linear Algebra Subprograms (BLAS) thread. The experiment's policy-key stream uses the same seed derivation with labels \texttt{C3-BENCH}, \nolinkurl{c3-step-2.5-search-quality-v1}, \texttt{medquad}, \texttt{source}, \texttt{minilm}, \texttt{100}, the case seed, \texttt{shardac-key}, and the policy index, joined by pipes in that order. Draw 32 bytes for each key; these are reproduction keys, not deployment secrets. Score batches of 32 queries in original order within each granted policy, with $B=128$, on the same candidates in all arms. Exclude padding and apply the descending-score, ascending-ID rule before truncation. Only \ExampleAvailable{} of the \ExampleQueries{} query evaluations have their paired answer authorized. Use all evaluations for ranking, not only those with the answer authorized. Executing the local replay script with the pinned search-audit code reproduced these evaluation counts and all checks in Table~\ref{tab:example}; because it reuses the frozen local arrays and implementation on the same machine, it verifies script executability rather than an independent reimplementation.

\begin{table}[htbp]
\centering\small
\caption{Frozen aggregate checks for the worked scenario. Missing IDs are the sum of reference positions lost across the cohort.}
\label{tab:example}
\begin{tabular}{lrr}
\toprule
Arm & Missing reference IDs & Exact ordered lists \\
\midrule
\CThreeRowsExample
\bottomrule
\end{tabular}
\end{table}

\paragraph{Topic variants.} Source policies above do not require clustering. For the topic variants, select text groups whose SHA-256 integer on the namespace-prefixed normalized text falls in the bottom fifth of the hash range. Normalize group keys by collapsing whitespace. Fit sublinear TF--IDF with English stop words, minimum document frequency 5, maximum document frequency 0.5, and at most 50,000 features. Use truncated SVD with at most 100 components, unit normalization, and $k$-means with ten initializations. Use four centers for BEIR-4 and nine for FiQA and MedQuAD. Freeze the fit and assign by nearest center, breaking exact distance ties by center index. For MedQuAD the pinned SVD and $k$-means random states are 250289960 and 1423660202. The local source manifest pins the exact software and seed derivation for all variants.

\section{Series and original sampling budgets}
\label{app:series}
In Table~\ref{tab:provenance}, each cell uses the indicated series and original per-class release budget. The x03 permuted control is descriptive; the reference assignment combines the separately tested x02, x03, x04, and x11 families. MiniLM at the remaining levels uses x05 whenever the cell was not already supplied by an earlier series; its own interval family remains separate. The additional encoder intervals in Table~\ref{tab:intervals} do not include MiniLM. The two x14 batches share one \QuarterFamily{}-contrast family, using per-contrast error budget \QuarterAlpha{} and radius \QuarterRadius{} before clipping. They were not corrected as two separate families.

\begin{table}[htbp]
\centering\small
\caption{Sources of the cell means in Table~\ref{tab:grid}. A release budget is the number of eligible pair draws in each class, including repetitions.}
\label{tab:provenance}
\begin{tabular}{clrr}
\toprule
$\lambda$ & Original series & Draws per class per release & Cells \\
\midrule
\CThreeRowsProvenance
\bottomrule
\end{tabular}
\end{table}

\begin{table}[htbp]
\centering\small
\caption{Position relative to zero of release-specific two-sided intervals for the additional encoders. Counts are based on unrounded intervals.}
\label{tab:intervals}
\begin{tabular}{lcrrrr}
\toprule
Series & $\lambda$ & Releases & Above zero & Contains zero & Below zero \\
\midrule
\CThreeRowsIntervals
\bottomrule
\end{tabular}
\end{table}

\clearpage
\paragraph{Assignment profiles.}
\label{app:profiles}
Table~\ref{tab:panel} gives the contrast curves in Fig.~\ref{fig:matched} and the changes in the two constituent means. Each row uses \PanelSeeds{} seed labels. The interval bound applies only to the change in their difference.

\begin{table}[!htb]
\centering\footnotesize
\caption{Mean difference by level. Endpoint changes are for open AUC ($O$), protected AUC ($P$) and their difference ($D$). Lower gives the simultaneous lower bound for the change in $D$. Rising counts seeds with strictly increasing $D$. Calculations use unrounded inputs}
\label{tab:panel}
\setlength{\tabcolsep}{2.45pt}
\renewcommand{\arraystretch}{1.17}
\resizebox{\linewidth}{!}{%
\begin{tabular}{@{}lllrrrrrrrrrr@{}}
\toprule
 & & & \multicolumn{5}{c}{Mean $D$ by assignment level $\lambda$} & \multicolumn{3}{c}{Endpoint change} & & \\
\cmidrule(lr){4-8}\cmidrule(lr){9-11}
Collection & Rule & Encoder & 0 & 0.25 & 0.5 & 0.75 & 1 & $O$ & $P$ & $D$ & Lower & Rising\\
\midrule
\PanelRows
\bottomrule
\end{tabular}}
\end{table}

\clearpage
\begingroup\small
\captionsetup{skip=5pt}
\setlength{\textfloatsep}{8pt}
\setlength{\intextsep}{8pt}
\setlength{\floatsep}{8pt}
\section{Exploratory geometry diagnostics}
\label{app:geometry}
Anisotropy averages cosine over distinct documents per corpus and encoder. We compute all squared chord distances on unit vectors in \texttt{float64} for nested ID-hash prefixes of \GeometrySubsets{} documents per corpus. TwoNN inverts the mean log ratio of second to first chord distances for $0<r_1<r_2$. All points enter the ten-nearest-neighbor graph. Hubness is its in-degree skewness including zeros. Normalized mutual information (NMI) divides by mean labeling entropy. We center it over distinct assignments per corpus, policy and level before replication across encoders. Label agreement enters separately.

Each fit uses one predictor scaled on unique units, stratum intercepts and crossed input-group and assignment random intercepts. Cell means retain only the input-group random intercept. We use restricted maximum likelihood with a fixed quasi-Newton optimizer (L-BFGS). Nonconvergence takes precedence over warnings. Either precludes interpretation (Table~\ref{tab:fits}).

Descriptive slopes for $D$ center within strata and keep the scale fixed when omitting a corpus, encoder or corpus--encoder group (Table~\ref{tab:slopes}). Retrieval slopes use within-corpus centering of group points, weighting seeds equally within scenarios and scenarios equally within groups. Conditional relevance is excluded.

\begin{table}[!ht]
\centering\footnotesize\renewcommand{\arraystretch}{.97}
\caption{Mixed-model diagnostics under the prespecified convergence and warning rules}
\label{tab:fits}
\begin{tabular}{lrrrr}
\toprule
Fit set & Attempted & Accepted & Warning & Nonconvergence \\
\midrule
\CThreeRowsFits
\bottomrule
\end{tabular}
\end{table}

\begin{table}[!ht]
\centering\footnotesize\renewcommand{\arraystretch}{.97}
\caption{Descriptive slopes for $D$ per predictor standard deviation. Ranges reflect group omissions}
\label{tab:slopes}
\begin{tabular}{lrr}
\toprule
Predictor & Slope & Group-exclusion range \\
\midrule
\CThreeRowsSlopes
\bottomrule
\end{tabular}
\end{table}

\section{Replacement relevance by encoder}
\label{app:repl-enc}
Table~\ref{tab:repl-enc} splits the counts in Table~\ref{tab:repl-relevance} by encoder. Each encoder uses the same repeated cohorts. Changes in known positives at ties can cancel within an encoder.

\begin{table}[!ht]
\centering\footnotesize\renewcommand{\arraystretch}{.97}
\setlength{\tabcolsep}{4pt}
\caption{Changes in known positives by encoder. See Table~\ref{tab:repl-relevance} for abbreviations}
\label{tab:repl-enc}
\begin{tabular}{lllrrrrrrrr}
\toprule
Arm & Encoder & Cutoff & Repl. & $P=0$ & $P=1$ & Dec. & Inc. & Unt. & Swap & Diff.\ sum \\
\midrule
\CThreeRowsReplrelenc
\bottomrule
\end{tabular}
\end{table}

\clearpage
\endgroup
\section{Authorized stability figures}
\label{app:figures}
\begin{figure}[!ht]
\centering
\includegraphics[width=\linewidth,height=.79\textheight,keepaspectratio]{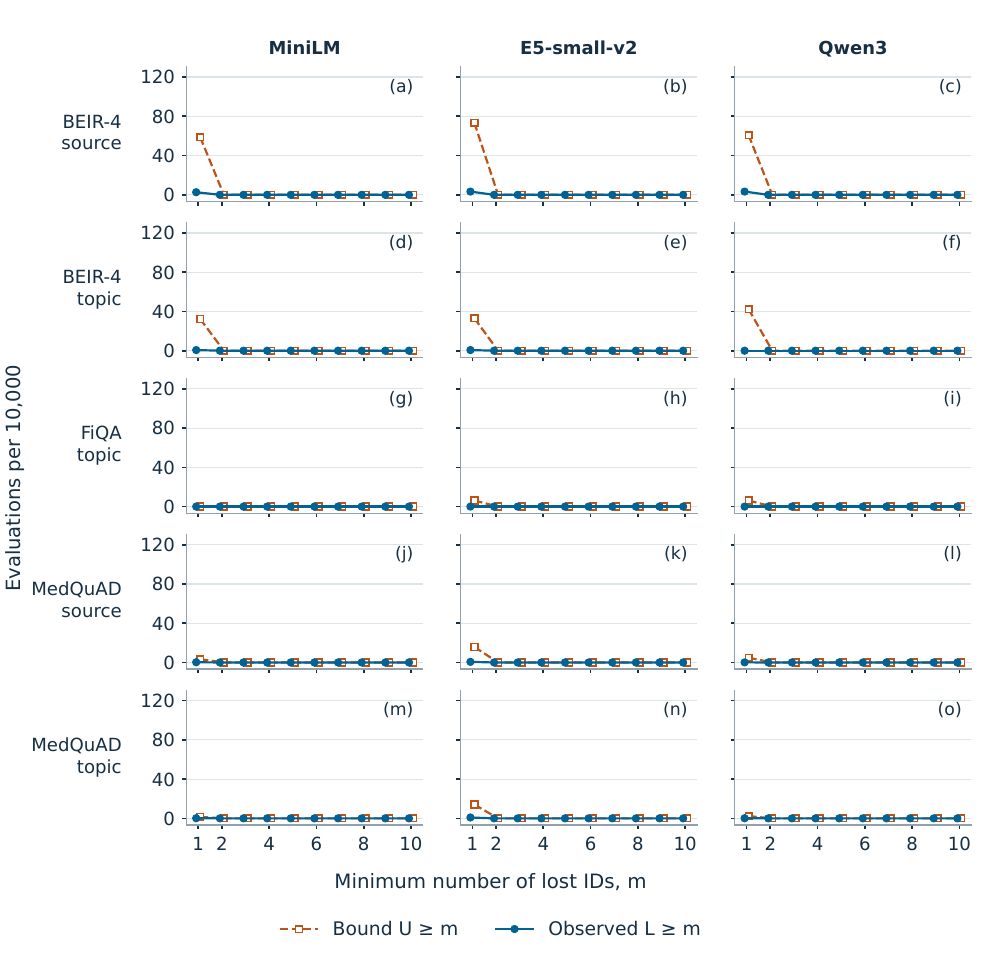}
\caption{Open scan in single precision. Circles show the observed number of evaluations losing at least $m$ identifiers per 10,000 evaluations. Squares show the bound from Eq.~\eqref{eq:bound}. Panels use the full cohort within each seed and average rates equally across seeds. Markers are offset at each integer threshold}
\label{fig:open-tails}
\end{figure}

\begin{figure}[p]
\centering
\includegraphics[width=\linewidth,height=.79\textheight,keepaspectratio]{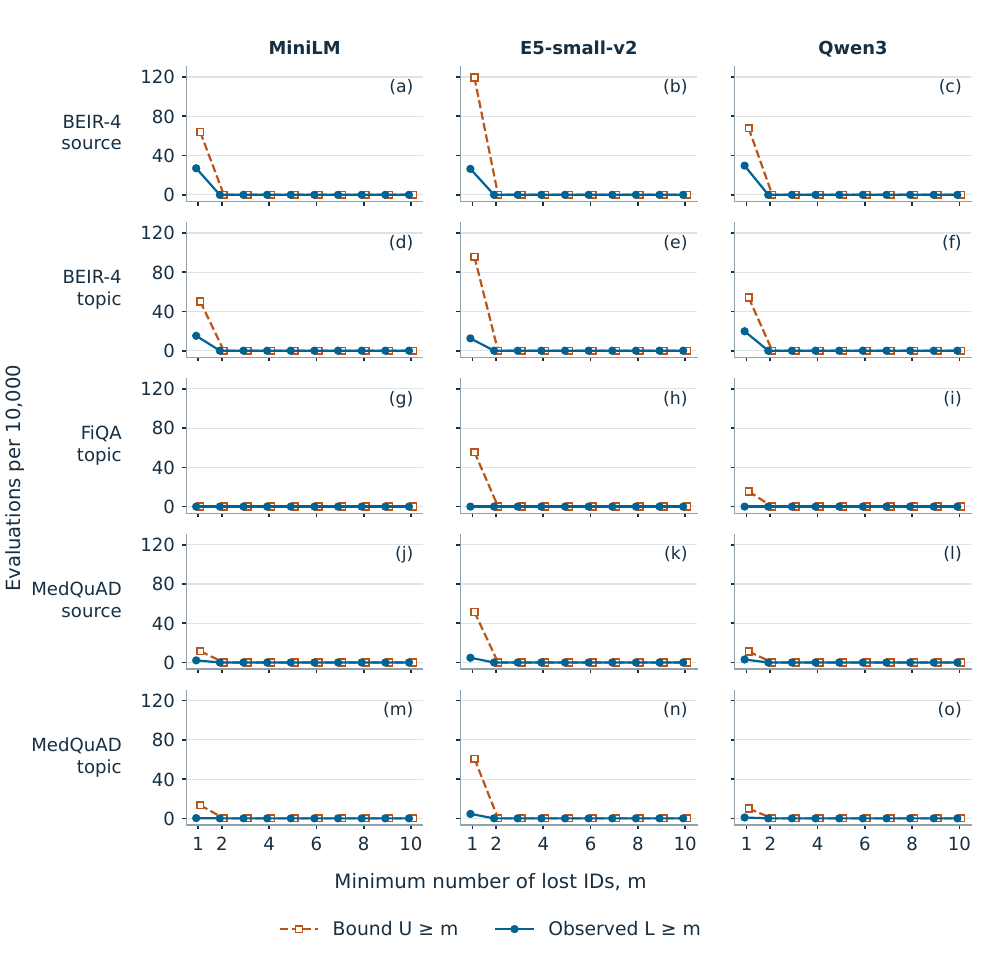}
\caption{Protected scan in single precision. Circles show the tail of the observed loss $L$ and squares the tail of its bound $U$, in evaluations per 10,000. Panels, denominators and scales match Fig.~\ref{fig:open-tails}. The bounds concern set membership}
\label{fig:protected-tails}
\end{figure}

\begin{figure}[p]
\centering
\includegraphics[width=\linewidth,height=.79\textheight,keepaspectratio]{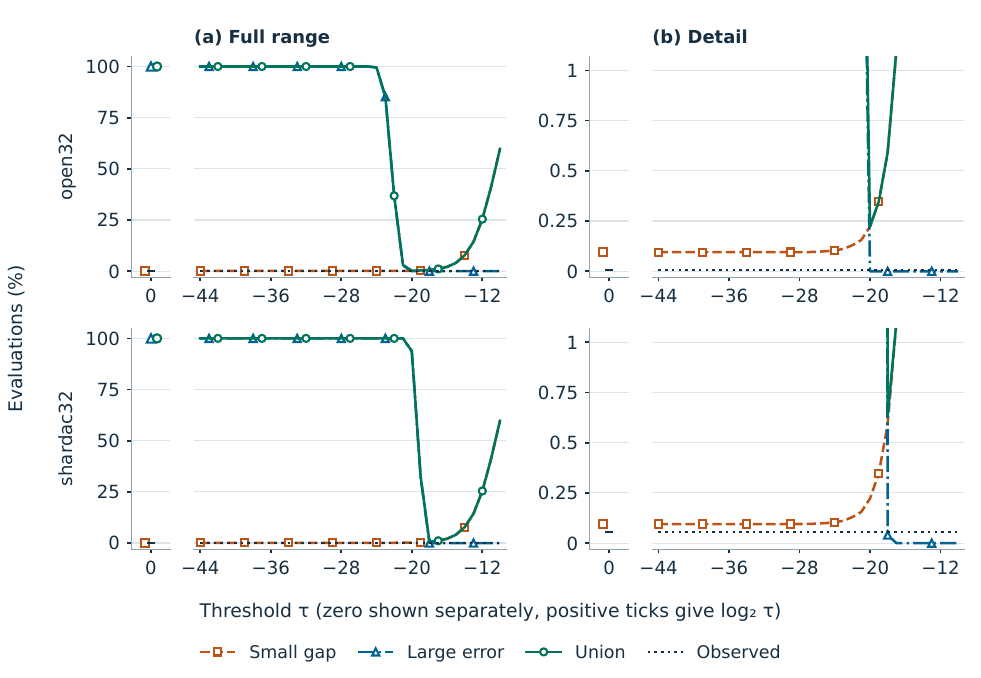}
\caption{Bound for at least one replacement as the threshold $\tau$ varies. Counts and denominators are summed across fixed cases within each arm. Squares mark the small-gap event and triangles the large-error event. Circles count their union once per evaluation. The horizontal dotted line gives the observed fraction with $L\ge1$. Zero is shown separately. The right column repeats the comparison on a narrower vertical scale}
\label{fig:thresholds}
\end{figure}

\clearpage
\begingroup\small
% Begin references.tex

% End references.tex
\endgroup

\begin{thebibliography}{99}
\small
\setlength{\itemsep}{3pt}

\bibitem[Ben Abacha and Demner-Fushman(2019)]{medquad}
Ben Abacha A, Demner-Fushman D (2019) A question-entailment approach to question answering. BMC Bioinformatics 20:511.
\url{https://doi.org/10.1186/s12859-019-3119-4}

\bibitem[Cernica and Popescu(2026)]{rotation}
Cernica I, Popescu N (2026) What a secret rotation buys: exact retrieval and measured leakage in vector databases. Applied Sciences 16(20):10259.
\url{https://doi.org/10.3390/app162010259}

\bibitem[Chase and Kamara(2010)]{chase}
Chase M, Kamara S (2010) Structured encryption and controlled disclosure. In: ASIACRYPT, pp 577--594.
\url{https://doi.org/10.1007/978-3-642-17373-8_33}

\bibitem[Facco et al.(2017)]{twonn}
Facco E, d'Errico M, Rodriguez A, Laio A (2017) Estimating the intrinsic dimension of datasets by a minimal neighborhood information. Scientific Reports 7:12140.
\url{https://doi.org/10.1038/s41598-017-11873-y}

\bibitem[Fuchsbauer et al.(2022)]{dcpe}
Fuchsbauer G, Ghosal R, Hauke N, O'Neill A (2022) Approximate distance-comparison-preserving symmetric encryption. In: Security and Cryptography for Networks, pp 117--144.
\url{https://doi.org/10.1007/978-3-031-14791-3_6}

\bibitem[Fuller et al.(2017)]{fuller}
Fuller B, Varia M, Yerukhimovich A et al (2017) SoK: Cryptographically protected database search. In: IEEE Symposium on Security and Privacy, pp 172--191.
\url{https://doi.org/10.1109/SP.2017.10}

\bibitem[Gollapudi et al.(2023)]{filtered}
Gollapudi S, Karia N, Sivashankar V et al (2023) Filtered-DiskANN: graph algorithms for approximate nearest neighbor search with filters. In: Proceedings of the ACM Web Conference, pp 3406--3416.
\url{https://doi.org/10.1145/3543507.3583552}

\bibitem[Grubbs et al.(2017)]{snapshot}
Grubbs P, Ristenpart T, Shmatikov V (2017) Why your encrypted database is not secure. In: Workshop on Hot Topics in Operating Systems.
\url{https://doi.org/10.1145/3102980.3103007}

\bibitem[Hoeffding(1963)]{hoeffding}
Hoeffding W (1963) Probability inequalities for sums of bounded random variables. J Am Stat Assoc 58(301):13--30.
\url{https://doi.org/10.1080/01621459.1963.10500830}

\bibitem[Lewis et al.(2020)]{lewis}
Lewis P, Perez E, Piktus A et al (2020) Retrieval-augmented generation for knowledge-intensive NLP tasks. In: Advances in Neural Information Processing Systems 33.
\url{https://proceedings.neurips.cc/paper/2020/hash/6b493230205f780e1bc26945df7481e5-Abstract.html}

\bibitem[Lin et al.(2021)]{lin}
Lin Z, Sekar V, Fanti G (2021) On the privacy properties of GAN-generated samples. Proc Mach Learn Res 130:1522--1530.
\url{https://proceedings.mlr.press/v130/lin21b.html}

\bibitem[McSherry and Najork(2008)]{ties}
McSherry F, Najork M (2008) Computing information retrieval performance measures efficiently in the presence of tied scores. In: Advances in Information Retrieval, ECIR.
\url{https://doi.org/10.1007/978-3-540-78646-7_38}

\bibitem[Mezzadri(2007)]{mezzadri}
Mezzadri F (2007) How to generate random matrices from the classical compact groups. Notices Amer Math Soc 54(5):592--604.
\url{https://arxiv.org/abs/math-ph/0609050}

\bibitem[Patel et al.(2024)]{acorn}
Patel L, Kraft P, Guestrin C, Zaharia M (2024) ACORN: performant and predicate-agnostic search over vector embeddings and structured data. Proc ACM Manag Data 2(3).
\url{https://doi.org/10.1145/3654923}

\bibitem[Radovanovi\'c et al.(2010)]{hubness}
Radovanovi\'c M, Nanopoulos A, Ivanovi\'c M (2010) Hubs in space: popular nearest neighbors in high-dimensional data. J Mach Learn Res 11:2487--2531.
\url{https://www.jmlr.org/papers/v11/radovanovic10a.html}

\bibitem[Thakur et al.(2021)]{beir}
Thakur N, Reimers N, R\"uckl\'e A, Srivastava A, Gurevych I (2021) BEIR: a heterogeneous benchmark for zero-shot evaluation of information retrieval models. In: NeurIPS Datasets and Benchmarks.
\url{https://datasets-benchmarks-proceedings.neurips.cc/paper_files/paper/2021/hash/65b9eea6e1cc6bb9f0cd2a47751a186f-Abstract-round2.html}

\bibitem[Yang et al.(2026)]{yang}
Yang K, Jang Y, Jang H, Choi K, Augenstein I, Lim H (2026) Reliable evaluation protocol for low-precision retrieval. In: Proceedings of the 64th Annual Meeting of the Association for Computational Linguistics, vol 2, pp 396--409.
\url{https://doi.org/10.18653/v1/2026.acl-short.33}
\end{thebibliography}
\end{document}